# Mixed-metal rhenates with a layered structure

Danrui Ni[a], Ruyi Ke[a], and R. J. Cava* [a]

[a]Department of Chemistry, Princeton University, Princeton, NJ 08544, United States

* Corresponding Author: Robert J. Cava (E-mail: rcava@princeton.edu)

## Abstract

The previously unreported anhydrous mixed-metal rhenate compounds $LiCr(ReO_4)_4$, $LiSc(ReO_4)_4$, $Li_2Zr(ReO_4)_6$, and the $Li_xFe_{2-x}(ReO_4)_4$ solid solution ($0 < x \leq 1$) were synthesized in air below 450 °C using solid-state methods. Their layered crystal structures were refined by single crystal diffraction in the *P*-3*m*1 space group (isostructural to the $\boldsymbol{M}(ReO_4)_2$), featuring an in-plane triangular lattice of ***M***O6 octahedra, and a double triangular layer of non-magnetic Re(VII)O4 tetrahedra, with disordered mixed metals on the ***M*** site. The long-range magnetic ordering is disrupted by the disorder, and the characterizations uncover their chemical composition complexity and atypical magnetic interactions.

## Introduction

In recent decades, materials with layered triangular lattice have drawn considerable research interest in solid state chemistry and condensed matter physics, as this type of motif is capable of accommodating strongly correlated magnetic moments alongside geometrically frustrated spins[1–3]. The materials with this lattice type may host strong magnetic exchange interactions, and/or frustration leading to macroscopic degeneracies, and thus can give rise to qualitatively new states of matter[3–5], and serve as a good ground to study exotic physical phenomena, including spin glasses, quantum spin liquids, and unconventional superconductors[6,7].

The anhydrous divalent metal rhenates $\boldsymbol{M}(ReO_4)_2$ is one of these systems which attract research attention[8], due to their layered crystal structures, featuring an in-plane “loose” triangular lattice of $\boldsymbol{M}^{2+}$O6 octahedra (where “loose” denotes that there are no sharing oxygens between the neighboring octahedra)[9]. Previous studies uncovered the rich physics and atypical spin correlations hosted by these rhenate compounds, which underscored their potential as candidates for functional quantum materials, and prospective value for future research[10]. Here, we expand this layered dirhenate family by multiplying the formulas into $\boldsymbol{M}(I)\boldsymbol{M}(III)(ReO_4)_4$ and $\boldsymbol{M}(I)_2\boldsymbol{M}(IV)(ReO_4)_6$, with more complex chemical compositions and complicated local environment of magnetic centers. Various anhydrous $Li\boldsymbol{M}(III)(ReO_4)_4$ and $Li_2\boldsymbol{M}(IV)(ReO_4)_6$ compounds were prepared using solid-state synthesis under 450 °C, as well as a $Li_xFe_{2-x}(ReO_4)_4$ solid solution ($0 < x \leq 1$) with mixed-valence Fe. These compounds have not been reported previously, and their structures and chemical compositions were refined, while the physical properties were characterized by magnetism and heat capacity measurements. Our results reveal the unconventional magnetic interactions and correlations of the layered mixed-metal rhenates, with disorder on the magnetic site, and present an approach for new quantum material fabrication and modification.

## Experimental

Various anhydrous mixed-metal rhenates were prepared as polycrystalline powders using solid-state synthesis methods. Metal oxides ($Sc_2O_3$, Alfa Aesar 99.99%) or metal chlorides (LiCl, Sigma-Aldrich 99+%; $FeCl_2 \cdot 4H_2O$, Sigma-Aldrich 99+%; $FeCl_3 \cdot 6H_2O$, Sigma-Aldrich 99+%; $ZrOCl_2 \cdot 8H_2O$, Alfa Aesar 99.9%) were used in the starting materials as the metal source. They were mixed based on stoichiometry, together with excess rhenium metal (Alfa Aesar, 99.99%), and annealed at 350 – 450 °C in air. After annealing for 2 days, samples were quickly transferred to the glove box chamber and quenched under vacuum from the annealing temperature, to avoid absorbing moisture during cooling. Due to the hygroscopicity of the materials, all the rhenate compounds were handled in an air-free atmosphere. The powder X-ray diffraction (PXRD) patterns were collected with a Rigaku Miniflex II diffractometer located inside a nitrogen-filled glove box, using Cu Kα radiation ($\lambda = 1.5406$ Å). Le Bail unit cell refinements were conducted using Topas software.

In order to grow single crystals of the mixed-metal rhenate series, different transport agents were tested for chemical vapor transport (CVT) in vacuum-sealed quartz tubes with temperature gradients (450 °C at the hot zone), and a mixed transport agent with $Re_2O_7$ plus iodine was finally adopted for $LiCr(ReO_4)_4$, $LiSc(ReO_4)_4$ and $Li_2Zr(ReO_4)_6$. The samples did not always transfer to the cold zone of the tubes during the reaction, but they would form larger particles with improved crystallinity at the hot zone after reannealing, resulting in small single crystals that could be isolated. For the $(Li,Fe)_2(ReO_4)_4$ series, it was noted that reannealing the samples in the sealed quartz tubes with transport agents can cause an increase in the Fe fraction in the formula and intensify the composition distribution. Thus to keep the consistent stoichiometry, heating the samples in the air for longer time was adopted, to increase the crystallinity and particle sizes for single crystal X-ray diffraction (SCXRD).

SCXRD characterizations were performed at 295 K under a protective nitrogen gas flow, with a Bruker D8 Quest Eco diffractometer equipped with a Photon III CPAD detector and monochromatic Mo Kα radiation ($\lambda = 0.71073$ Å). The crystal structure refinements were carried out by using the SHELXTL Software Package[11,12]. The occupancy ratios on the disordered site were fixed to the stoichiometric ones during the refinement, while approximate values of the occupancy fractions were also refined respectively for reference, which are relatively close to the suggested stoichiometry.

Scanning electron microscopy (SEM) with energy-dispersive X-ray spectroscopy (EDX) characterizations were conducted on a Quanta 200 FEG environmental scanning electron microscope equipped with an Oxford EDX system for elemental analysis.

Magnetization and heat capacity measurements were carried out in a Quantum Design PPMS (Dynacool), equipped with a vibrating sample magnetometer (VSM), with efforts made to minimize contact of the hygroscopic materials with the moisture in the air. Magnetic susceptibility was defined as M/H, and the temperature-dependent magnetization (M) was measured in an applied magnetic field (H) of 0.1T on powder samples. Powder samples were also cold pressed into pellets that are sufficiently dense for heat capacity measurements (except for $Fe(ReO_4)_2$, whose heat capacity was measured using a small piece of CVT-grown single crystals[10]). For these and all other cases, transfers were performed very rapidly to prevent hydrate formation.

## Results and discussion

$LiCr(ReO_4)_4$, $LiFe(ReO_4)_4$, $LiSc(ReO_4)_4$, and $Li_2Zr(ReO_4)_6$ are prepared as described, with the sample’s color listed in **Table S1**. These formulas can be considered as an extension of the reported divalent metal rhenate $\boldsymbol{M}(ReO_4)_2$ series[10], as they double or triple the original formula, expanding the $\boldsymbol{M}^{2+}$ dirhenate into the $\boldsymbol{M}^{1+}$ plus $\boldsymbol{M}^{3+}$ and two $\boldsymbol{M}^{1+}$ plus one $\boldsymbol{M}^{4+}$, and therefore introducing different ***M*** ions into the system. The PXRD patterns in **Figure 1** and **Figure S1-S5** show a similar structure type for these compounds, and SCXRD refinements (**Table 1** and **Table S2, S3**) indicate the same layered *P*-3*m*1 unit cell, with a loose triangular in-plane lattice, but a random occupancy of different ***M*** metals with disorder on the 1*a* Wyck. site (which has been refined and confirmed by SCXRD). As shown in **Figure 1C**, Li and the other metal are disordered on the 1*a* site of the standardized *P*-3*m*1 unit cell, with an octahedral coordination which is corner-connected to ReO4 tetrahedra, forming a large triangular lattice in the *ab*-plane. There is no indication of long-range ordering, and this mixed occupancy of the two metals indicates their random distribution on average detected by SCXRD. It can be viewed through an in-plane direction (perpendicular to the *c*-axis), that the single layer of the mixed-metal ***M***O6 octahedra is sandwiched by two layers of non-magnetic $Re^{7+}$O4 tetrahedra, forming a block unit stacking along *c*-axis, while the unshared apical oxygen atom (2*d* Wyck. site) in each ReO4 interpenetrates the adjacent blocks. The separation between the mixed-metal site is at ~5.6 to 5.8 Å intraplane (the lattice parameter *a* of the unit cells) and around 6.12 to 6.16 Å interplane (the lattice parameter *c* of the unit cells). The difference between the intra- and inter-plane distances is relatively small compared to other traditional two-dimensional materials whose layers are separated by van der Waals gaps[13,14]. Le Bail fitting confirms the bulk consistency of the samples with the SCXRD refinements (**Figure 1A, 1B**, and **Figure S1-S5**), while some very small extra peaks were also found in some of the patterns (as labeled in **Figures 1B** and **2A**), which may come from small amounts of impurities (rhenium oxides, lithium rhenate ternaries, and other metal oxides), or a potential sublattice due to the different disorder degrees of the mixed metals (but at a very low fraction of the bulk and thus wasn’t detected by SCXRD). This also validates the concept that $\boldsymbol{M}(I)\boldsymbol{M}(III)(ReO_4)_4$ and $\boldsymbol{M}(I)_2\boldsymbol{M}(IV)(ReO_4)_6$, are the expansion of the original $\boldsymbol{M}(ReO_4)_2$ dirhenate system.

The synthesis of both $Fe(II)(ReO_4)_2$ and $LiFe(III)(ReO_4)_4$ further enables the preparation of a full solid solution series of $(Li,Fe)_2(ReO_4)_4$, with mixed-valence Fe in the system. As shown in **Figure 2A**, the $Li_xFe_{2-x}(ReO_4)_4$ solid solution ($0 < x \leq 1$) has been prepared in the *P*-3*m*1 structure with Li-Fe disorder. A peak position shift can be observed in the patterns with the varying composition fraction (x in $Li_xFe_{2-x}(ReO_4)_4$), which is caused by the lattice parameters’ variation, as plotted in **Figure 2B**. It is revealed that the compounds with disordered occupancies have their lattice parameters’ variation more consistent with the Vegard’s law, while $Fe(ReO_4)_2$ ($x = 0$), with fully Fe-occupied triangular lattice and no disorder, appears to be somewhat distinct in the trend. EDX of SEM was employed to confirm the uniformity and the chemical composition for all the mixed-metal rhenate compounds and the results are consistent with the expectation (see the **Table S1**). Our magnetism studies also confirmed the disorder-induced randomness and the coexisting of Fe(II) and Fe(III) in the mixed-valence $(Li,Fe)_2(ReO_4)_4$ compounds. These synthesis results demonstrate the tolerance of this layered rhenate system, to include multiple different metals with octahedral coordination on the widely separated triangular site, and also reflect the versatility and operability of this material type.

Spins arranged on the triangular in-plane lattice with on-site disorder can give rise to atypical magnetic interactions and different phenomena. The magnetic behavior of the mixed metal rhenates then has been studied based on the characterizations of temperature-dependent magnetic susceptibility, field-dependent magnetization, and heat capacity. As shown in **Figure 3** and **Figure 4**, magnetic susceptibility ($\chi$ = M/H) was measured on polycrystalline powders of the magnetic samples from 1.8 to 300 K, under a magnetic field of 0.1T, both zero-field-cooled (ZFC) and field-cooled (FC). Transitions below 10 K can be observed in the magnetic susceptibility plots of these samples with a ZFC-FC deviation, and their measured transition temperatures ($T_A$), obtained respectively from the $d\chi/dT$ curves, are listed in **Table 2**. It is noted that the formulas with mixed-valence Fe in $(Li,Fe)_2(ReO_4)_4$ series tend to have a broader anomaly in their ZFC curves, which can be revealed more obviously in **Figure 5A**, when plotting all the ZFC magnetic susceptibility per Fe of the $(Li,Fe)_2(ReO_4)_4$ samples together for comparison. This may indicate a more complicated situation of magnetic transitions coming from the mixed-valence Fe in the compounds. The coexistence of two transitions respectively from Fe(II) and Fe(III) is also consistent with the observation in heat capacity measurements, which will be discussed later.

Curie-Weiss fitting was conducted on the high-temperature range of the curves (from 130-300 K) with Equation (1), as shown in **Figure S6** for each magnetic compound, whose fitting results are also summarized in **Table 2.**

$$\chi - \chi_0 = \frac{C}{T - \theta} \qquad (1)$$

According to the Curie-Weiss temperature $\theta$, the interactions tend to be antiferromagnetic (AFM) for $LiCr(ReO_4)_4$ (a negative $\theta$), and ferromagnetic ordering for the $(Li,Fe)_2(ReO_4)_4$ series. Compared to the observed transition temperature at around 7 K, a small degree of magnetic frustration may be preserved in $LiCr(ReO_4)_4$, as the absolute value of its fitted $\theta \approx 2.6\ T_A$. The effective moments were calculated as $\mu_{\text{eff}} = \sqrt{8C}$ (it was calculated as an average per Fe atom in the mixed-valence $(Li,Fe)_2(ReO_4)_4$ compounds). Comparing to the calculated spin-only moment $\mu_s$ ($\mu_s = g\sqrt{S(S+1)}$, where $S$ is the total spin of the paramagnetic center and $g \approx 2.00$), it is revealed that these compounds tend to have a $\mu_{\text{eff}}$ higher than $\mu_s$, which may suggest strong spin-orbit coupling or other interactions in addition to the spin-only contribution in the system.

Field-dependent magnetization (M-H curves) was measured for the magnetic formulas from -9 T to 9 T at 2 K and 250 K, plotted in **Figure 3** and **4**, where most of the samples present an essentially linear variation for their 250 K M-H. At 2 K, the compounds in $(Li,Fe)_2(ReO_4)_4$ series show an S-shaped trend in general, while $LiCr(ReO_4)_4$, exhibits more linear behavior with a weak hysteresis, and unsaturated magnetization in the -9 to 9 T range, as it ends at around 0.75 $\mu_B$ at high magnetic field which is much lower than the expectation for the spin-only saturation moment of $Cr^{3+}$ in $d^3$ configuration ($M_{\text{sat}} = gS\mu_{\text{B}}$ with $g$ = 2). This suggests that this compound has a relatively high saturation field limit, while the small hysteresis at around -2 to 2 T may uncover more complicated magnetic interactions at low temperature in addition to a simple collinear AFM state.

On the other hand, for $(Li,Fe)_2(ReO_4)_4$ series, weak hysteresis can also be observed in the 2 K loops of the mixed-valence members (in line with the ferromagnetism description by their Curie-Weiss θ), while $LiFe(ReO_4)_4$ presents an S-shape M-H curve with a saturation at around 5 $\mu_B$ at high magnetic field, consistent with the expected value of spin-only saturation moment for high-spin $d^5$ configuration of $Fe^{3+}$. The hysteresis opening for the $LiFe(ReO_4)_4$ one is very weak and tiny, which can hardly be viewed in the zoomed-in inset of **Figure 5B**. The extracted coercive fields and remnant magnetizations for the hysteresis of the M-H curves are presented in **Table 2**. The introduction of disorder into the system changed the M-H hysteresis behavior, and the Li0.25 sample exhibits the largest opening. As shown in the comparison of M-H loops at 2 K of $(Li,Fe)_2(ReO_4)_4$ series in **Figure 5B**, with increasing Li content, the loops evolve from a more "rectangular" shape to a more "rounded" one, with a more gradual approach to saturation. For the disordered samples, a higher saturation moment value at high magnetic field can be observed with more Li in the formula, which is consistent with the increasing $Fe^{3+}$ to $Fe^{2+}$ ratio in the system. It is noted that $Fe(ReO_4)_4$ with pure $Fe^{2+}$ has its magnetization approaching the spin-only saturation moment at high magnetic field[10] (**Figure S7**), which falls in the middle of the disordered series (**Figure 5B**). That may be related to the mixed valence and the randomness in the disordered system.

Heat capacity was then measured on the cold-pressed pellets of polycrystalline mixed-metal rhenate samples (**Figure 6** and **7**). Transitions are seen below 10 K which correspond to the anomalies in their magnetic susceptibility. However these observed transitions are different from the sharp λ-type peaks, exhibited in the heat capacity measurements of the traditional disorder-free $\boldsymbol{M}(II)(ReO_4)_2$[10]. Instead they are broadened and suppressed humps, suggesting that for mixed metal rhenates, the development of long-range magnetic order is disrupted by the disorder on the magnetic site, which may trigger short-range correlations and more complicated magnetic interactions, and therefore potentially lead to some interesting quantum phenomena and properties[15]. The magnetic contribution to the heat capacity was obtained by subtracting the phonon contribution ($C_{mag} = C_{total} - C_{phonon}$), where the $C_{phonon}$ was estimated using a nonmagnetic analogy with appropriate scaling as the lattice reference ($LiSc(ReO_4)_4$, as shown in **Figure S8**), and the $C_{mag}/T$ is plotted respectively in **Figure 6** and **7** (while for $Fe(ReO_4)_2$, its heat capacity fitting and $C_{mag}/T$ behaviors have been reported in Ref. [10] and can be found in **Figure S7)**. The recovered entropy ΔS released from the magnetic transitions, was then estimated by integrating the anomaly in $C_{mag}/T$, which appears to be obviously lower than the total values of theoretical spin entropy $R\ln(2S+1)$ (despite some of the transition peaks could be incomplete at 2 K for some mixed-metal rhenate compounds). This is consistent with the expectation of a triangular lattice system with disorder on its magnetic site. Additionally, the disordered magnetic rhenate samples tend to show non-zero entropy at 0 K (for example it is clearer in the $C_{mag}/T$ curve of $LiCr(ReO_4)_4$), in other words they may have a slight entropy residual when approaching 0 K (as shown in a more zoomed-in view of $LiCr(ReO_4)_4$ and $LiSc(ReO_4)_4$ in **Figure S9**). These observations are also reasonable considering the disorder-induced randomness and magnetic frustration in the system. Furthermore, as shown in **Figure 5C** for $(Li,Fe)_2(ReO_4)_4$ (especially the heat capacity at ~20 K), the rhenate without disorder ($Fe_2(ReO_4)_4$) generally exhibits a lower heat capacity than the disordered members at temperatures away from the transition anomalies (while for the disordered mixed-metal $(Li,Fe)_2(ReO_4)_4$ series, higher Li content leads to a lower heat capacity instead, as is particularly clear at around 20 K), which may also be related to the contribution of disorder on the in-plane triangular lattice.

To further understand these transitions, magnetic fields up to 5 T were applied when measuring heat capacity between 2-20 K. Interestingly, the broad hump of $LiCr(ReO_4)_4$ sample remains nearly unchanged under the applied magnetic field up to 5 T (it is more obvious in the $C_{mag}/T$ plots in the inset of **Figure 6**), which indicates a robust resistance against the external magnetic fields of this compound, different from other *P*-3*m*1 rhenates in this family (an example for comparison of $Fe(ReO_4)_4$ is shown in **Figure S10**). In contrast, the humps of the $(Li,Fe)_2(ReO_4)_4$ samples get obviously suppressed, further broadened, and shifted to higher temperatures under applied magnetic fields, indicating more field-sensitive transitions in the $(Li,Fe)_2(ReO_4)_4$ series, while $LiCr(ReO_4)_4$ may have a more robust ordered state. While the magnetic-side disorder of the triangular lattice may contribute to the broadened heat capacity humps, observed commonly in these magnetic mixed-metal rhenate compounds, there on the other hand can be some difference in their underlying correlations between different magnetic centers, according to their distinct responses to external magnetic field.

Additionally, for the $(Li,Fe)_2(ReO_4)_4$ series, there is an observable variation of the hump position and shape of the heat capacity curve with changing Li content (**Figure 5C**). It is revealed more apparently in the $C_{mag}/T$ curves in **Figure 5D**, and two transitions can be distinguished in the mixed-valence members, corresponding to the behavior in their magnetic susceptibility measurements. It confirms that Fe(II) and Fe(III) coexisting in the loose triangular lattice arouse their respective magnetic transition, while Fe(II)'s is around 7-8 K and Fe(III)'s is at lower temperature (~ 2 to 3 K). With varying Li contents, the anomaly positions in $C_{mag}/T$ don't shift much, but their heights alter following the expected ratio change of Fe(II):Fe(III). This indicates the capacity of this *P*-3*m*1 rhenate system, to host more than one type of magnetic centers with individual magnetic order, coexisting on the layered loose triangular lattice, as well as its potentiality for complex quantum magnetism and multiple functions. In general, these characterizations of magnetism and heat capacity of the *P*-3*m*1 mixed-metal rhenate compounds have revealed their unconventional pseudospin physics and exotic behavior, and may bring research interest to their local environment and short-range correlations due to their chemical compositional complexity.

# Conclusions

The previously unreported, anhydrous mixed-metal rhenate quantum materials, $LiSc(ReO_4)_4$, $LiCr(ReO_4)_4$, $Li_2Zr(ReO_4)_6$, and the mixed-valence $Li_xFe_{2-x}(ReO_4)_4$ solid solution ($0 < x \leq 1$), were prepared by solid-state methods below 450 °C in air, to preserve the Re+7 valence. Their crystal structures were refined by SCXRD to have *P*-3*m*1 symmetry, isostructural to the previously reported $\boldsymbol{M}(II)(ReO_4)_2$ family, and the consistency of the bulk samples with the refined structures was confirmed by PXRD. The synthesis proves the feasibility of making $\boldsymbol{M}(I)\boldsymbol{M}(III)(ReO_4)_4$ and $\boldsymbol{M}(I)_2\boldsymbol{M}(IV)(ReO_4)_6$ as an extension of *P*-3*m*1 dirhenate, as well as the versatility of this material type. Their layered crystal structure with the loose triangular lattice, of disordered metals randomly mixing on the in-plane site, leads to complex magnetic behaviors and unconventional physical phenomena, uncovered by magnetism and heat capacity measurements. For magnetic mixed-metal rhenates, transitions were seen below 10 K with ZFC/FC bifurcation and weak hysteresis in M-H loops, while long-range magnetic ordering is disrupted by the induced disorder on the magnetic site. Additionally, two individual transitions can be detected in the $(Li,Fe)_2(ReO_4)_4$ compounds with mixed-valence Fe. The current results suggest that these structurally layered mixed-metal rhenate materials with a widely separated triangular lattice, appear to be of future research interest for the short-range correlations and local spin environment, which may inspire the fabrication and modification for functional quantum materials.

# Supporting Information description

The Supporting Information contains SEM/EDX results, single-crystal crystallographic data, additional PXRD patterns with Le Bail fits, Curie−Weiss analysis, additional heat capacity data, and magnetism and heat capacity behavior of reported $Fe(ReO_4)_2$ compound for comparison.

## Appendix

CCDC deposition numbers 2606418-2606424 contain the crystallographic data, which can be obtained free of charge.

## Acknowledgements

This research was primarily funded by the U.S. Department of Energy, Office of Science, National Quantum Information Science Research Centers, Co-design Center for Quantum Advantage (C2QA) under grant DE-SC0012704. The authors acknowledge the valuable discussion and input of Prof. Sanfeng Wu and Prof. Nai Phuan Ong, as well as the use of the Imaging and Analysis Center (IAC) operated by the Princeton Materials Institute at Princeton University, which is supported in part by the Princeton Center for Complex Materials (PCCM), a National Science Foundation (NSF) Materials Research Science and Engineering Center (MRSEC; DMR-2614599).

## Conflicts of interest

The authors declare that they have no known competing financial interests or personal relationships that could have appeared to influence the work reported in this paper.

## Author Contributions

All authors have given approval to the final version of the manuscript.

## Data Availability

The data that support the findings of this study are available from the corresponding author upon reasonable request.

**Table 1.** Atomic coordinates and equivalent isotropic displacement parameters for mixed-metal rhenates $Li\boldsymbol{M}(III)(ReO_4)_4$ and $Li_2\boldsymbol{M}(IV)(ReO_4)_6$ at 295 K. Li and ***M*** are located at 1*a* Wyck. site after crystal data stardardization. $U_{eq}$ is defined as one-third of the trace of the orthogonalized $U_{ij}$ tensor ($Å^2$), and constrained equal for disordered metal atoms at the same site. The occupancy ratios on the disordered site were fixed to the stoichiometry. The standard deviations are indicated by the values in parentheses.

*P*-3*m*1 $Li_2Zr(ReO_4)_6$:

| Atom | Wyck. | $x$ | $y$ | $Z$ | $U_{eq}$ | Occ. |
|---|---|---|---|---|---|---|
| Zr1 | 1*a* | 0.00000 | 0.00000 | 0.00000 | 0.0169(11) | 0.3334 |
| Li1 | 1*a* | 0.00000 | 0.00000 | 0.00000 | 0.0169(11) | 0.6666 |
| Re1 | 2*d* | 0.66667 | 0.33333 | 0.28538(9) | 0.0163(3) | 1 |
| O1 | 6*i* | 0.8287(7) | 0.6573(13) | 0.1909(11) | 0.0395(16) | 1 |
| O2 | 2*d* | 0.66667 | 0.33333 | 0.5623(17) | 0.042(3) | 1 |

*P*-3*m*1 $LiSc(ReO_4)_4$:

| Atom | Wyck. | $x$ | $y$ | $Z$ | $U_{eq}$ | Occ. |
|---|---|---|---|---|---|---|
| Sc1 | 1*b* | 0.00000 | 0.00000 | 0.50000 | 0.0183(15) | 0.5 |
| Li1 | 1*b* | 0.00000 | 0.00000 | 0.50000 | 0.0183(15) | 0.5 |
| Re1 | 2*d* | 0.66667 | 0.33333 | 0.21382(9) | 0.0156(2) | 1 |
| O1 | 6*i* | 0.8279(7) | 0.6558(13) | 0.3059(11) | 0.0401(16) | 1 |
| O2 | 2*d* | 0.66667 | 0.33333 | 0.9376(16) | 0.041(3) | 1 |

*P*-3*m*1 $LiCr(ReO_4)_4$:

| Atom | Wyck. | $x$ | $y$ | $Z$ | $U_{eq}$ | Occ. |
|---|---|---|---|---|---|---|
| Cr1 | 1*b* | 0.00000 | 0.00000 | 0.50000 | 0.0145(7) | 0.5 |
| Li1 | 1*b* | 0.00000 | 0.00000 | 0.50000 | 0.0145(7) | 0.5 |
| Re1 | 2*d* | 0.66667 | 0.33333 | 0.22018(5) | 0.01664(19) | 1 |
| O1 | 6*i* | 0.3358(8) | 0.1679(4) | 0.3136(7) | 0.0394(11) | 1 |
| O2 | 2*d* | 0.66667 | 0.33333 | 0.9447(12) | 0.0396(19) | 1 |

*P*-3*m*1 $LiFe(ReO_4)_4$:

| Atom | Wyck. | $x$ | $y$ | $Z$ | $U_{eq}$ | Occ. |
|---|---|---|---|---|---|---|
| Fe1 | 1*a* | 0.00000 | 0.00000 | 0.00000 | 0.0090(8) | 0.5 |
| Li1 | 1*a* | 0.00000 | 0.00000 | 0.00000 | 0.0090(8) | 0.5 |
| Re1 | $2d$ | 0.66667 | 0.33333 | 0.28258(8) | 0.0149(2) | 1 |
| O1 | $6i$ | 0.8311(6) | 0.6622(12) | 0.1890(9) | 0.0391(14) | 1 |
| O2 | $2d$ | 0.66667 | 0.33333 | 0.5583(14) | 0.037(3) | 1 |

*P*-3*m*1 $Li_{0.75}Fe_{1.25}(ReO_4)_4$:

| Atom | Wyck. | $x$ | $y$ | $Z$ | $U_{eq}$ | Occ. |
|---|---|---|---|---|---|---|
| Fe1 | $1b$ | 0.00000 | 0.00000 | 0.50000 | 0.0138(9) | 0.625 |
| Li1 | $1b$ | 0.00000 | 0.00000 | 0.50000 | 0.0138(9) | 0.375 |
| Re1 | $2d$ | 0.66667 | 0.33333 | 0.78293(9) | 0.0142(3) | 1 |
| O1 | $6i$ | 0.8308(6) | 0.6617(13) | 0.6913(10) | 0.0365(16) | 1 |
| O2 | $2d$ | 0.66667 | 0.33333 | 0.0614(16) | 0.035(3) | 1 |

*P*-3*m*1 $Li_{0.5}Fe_{1.5}(ReO_4)_4$:

| Atom | Wyck. | $x$ | $y$ | $Z$ | $U_{eq}$ | Occ. |
|---|---|---|---|---|---|---|
| Fe1 | $1a$ | 0.00000 | 0.00000 | 0.00000 | 0.0127(5) | 0.75 |
| Li1 | $1a$ | 0.00000 | 0.00000 | 0.00000 | 0.0127(5) | 0.25 |
| Re1 | $2d$ | 0.66667 | 0.33333 | 0.28415(7) | 0.01407(17) | 1 |
| O1 | $6i$ | 0.8302(5) | 0.6604(9) | 0.1919(8) | 0.0365(11) | 1 |
| O2 | $2d$ | 0.66667 | 0.33333 | 0.5615(12) | 0.034(2) | 1 |

*P*-3*m*1 $Li_{0.25}Fe_{1.75}(ReO_4)_4$:

| Atom | Wyck. | $x$ | $y$ | $Z$ | $U_{eq}$ | Occ. |
|---|---|---|---|---|---|---|
| Fe1 | $1a$ | 0.00000 | 0.00000 | 0.00000 | 0.0152(5) | 0.875 |
| Li1 | $1a$ | 0.00000 | 0.00000 | 0.00000 | 0.0152(5) | 0.125 |
| Re1 | $2d$ | 0.66667 | 0.33333 | 0.71496(6) | 0.01405(17) | 1 |
| O1 | $6i$ | 0.8291(4) | 0.6583(8) | 0.8077(7) | 0.0350(10) | 1 |
| O2 | $2d$ | 0.66667 | 0.33333 | 0.4387(11) | 0.0345(19) | 1 |

**Table 2.** The magnetic anomaly temperature ($T_A$) from magnetic susceptibility (MT) and heat capacity (HC) measurements, the effective moment ($\mu_{\text{eff}} = \sqrt{8C}$) and Curie-Weiss temperature (θ) obtained from Curie-Weiss fitting, as well as the coercive fields ($H_c$) and remnant magnetizations ($M_r$) extracted from the 2 K hysteresis, for magnetic mixed-metal rhenate samples.

| Formula | $T_{A\ (MT)}$ (K)* | $T_{A\ (HC)}$ (K) | $\mu_{\text{eff}}$ | θ (K) | $H_c$ (T) | $M_r$ (emu/mol) |
| --- | --- | --- | --- | --- | --- | --- |
| $LiCr(ReO_4)_4$ | 7.2 | 7.4 | 4.3 | -18.8 | 0.086 | 62 |
| $Li_{0.25}Fe_{1.75}(ReO_4)_4$ | 3.6 | 3.6 / 8.8 | 6.0 | +15.0 | 0.046 | 15138 |
| $Li_{0.5}Fe_{1.5}(ReO_4)_4$ | 3.5 | 3.6 / 8.1 | 6.1 | +17.1 | 0.056 | 12242 |
| $Li_{0.75}Fe_{1.25}(ReO_4)_4$ | 3.5 | 2.1 / 6.6 | 6.0 | +17.7 | 0.038 | 5270 |
| $LiFe(ReO_4)_4$ | 2.9 | ≤ 2 | 6.4 | + 8.3 | 0.010 | 709 |
| $^{10}Fe(ReO_4)_2$ SC | 8.9 | 8.3 | 6.9 | -6.9 (out-of-plane) | 0.0013 | 182 |
| | | | | -14.8 (in-plane) | 0.0015 | 372 |

* Obtained according to the dχ/dT curves

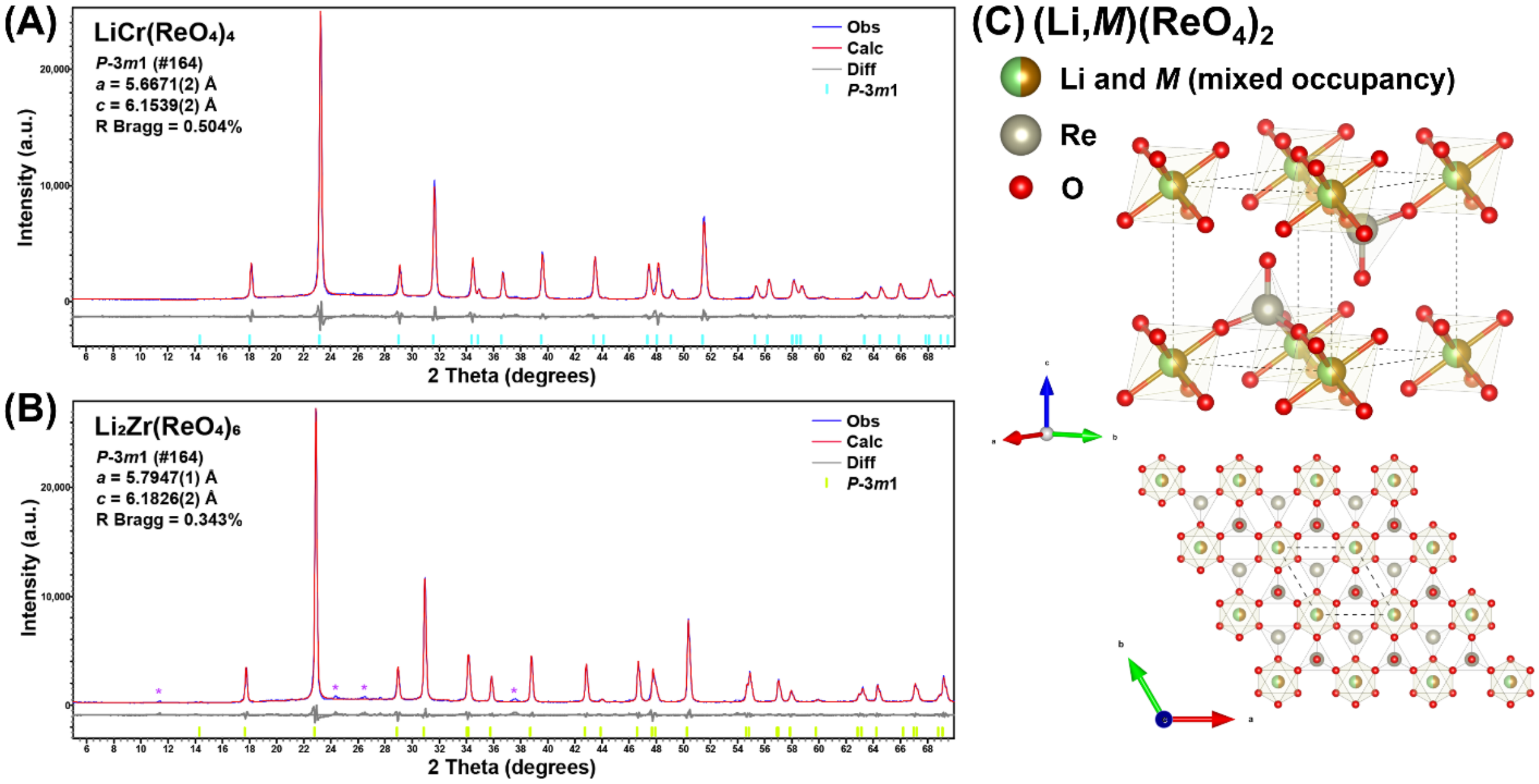

**Figure 1.** Representative PXRD patterns with Le Bail fits for (A) $LiCr(ReO_4)_4$ and (B) $Li_2Zr(ReO_4)_4$. * labels the tiny amounts of potential impurity peaks in the pattern. (C) The *P*-3*m*1 unit cell of mixed-metal $(Li,\boldsymbol{M})(ReO_4)_2$, with the view through the *c*-axis. The bicolor sphere represents the disordered mixed occupancy of Li and the other transition metal.

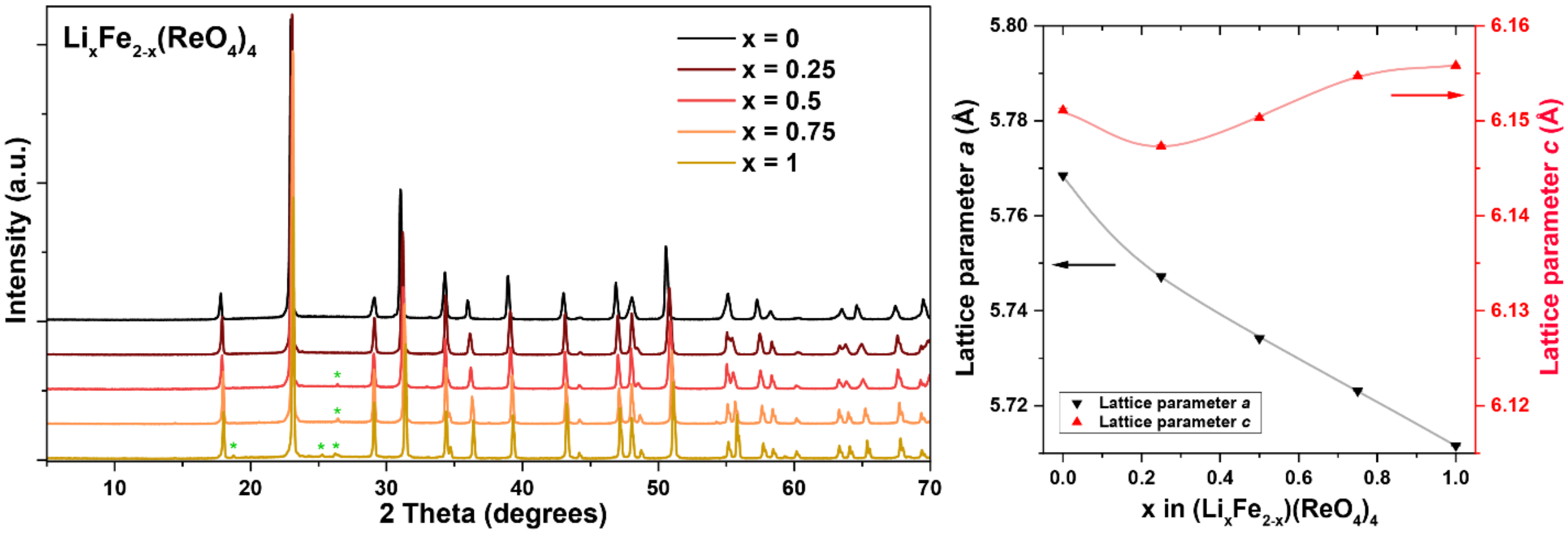

**Figure 2.** PXRD patterns stacked with different Li to Fe ratios of the $Li_xFe_{2-x}(ReO_4)_4$ ($0 < x \leq 1$) compounds (left). * labels the tiny amounts of potential impurity peaks in the patterns. Lattice parameter variations with different Li ratio x (of $Li_xFe_{2-x}(ReO_4)_4$) are plotted in the right panel, with the error bars smaller than the points in the plots.

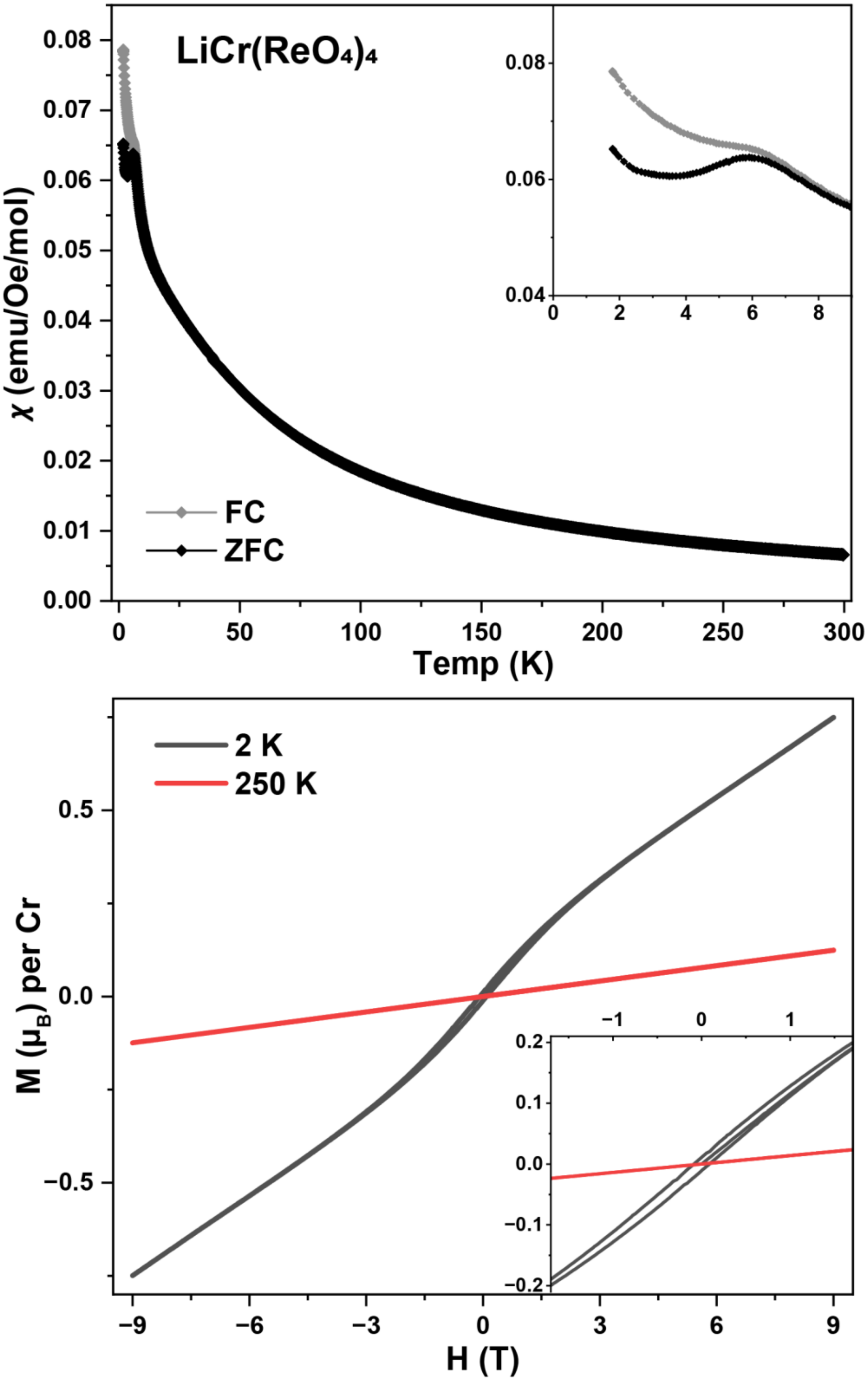

**Figure 3.** The magnetic susceptibility measured from 1.8 to 300 K under 0.1T (ZFC & FC) for $LiCr(ReO_4)_4$ polycrystalline powders (top), together with the field-dependent magnetization data collected at 2 K and 250 K (bottom).

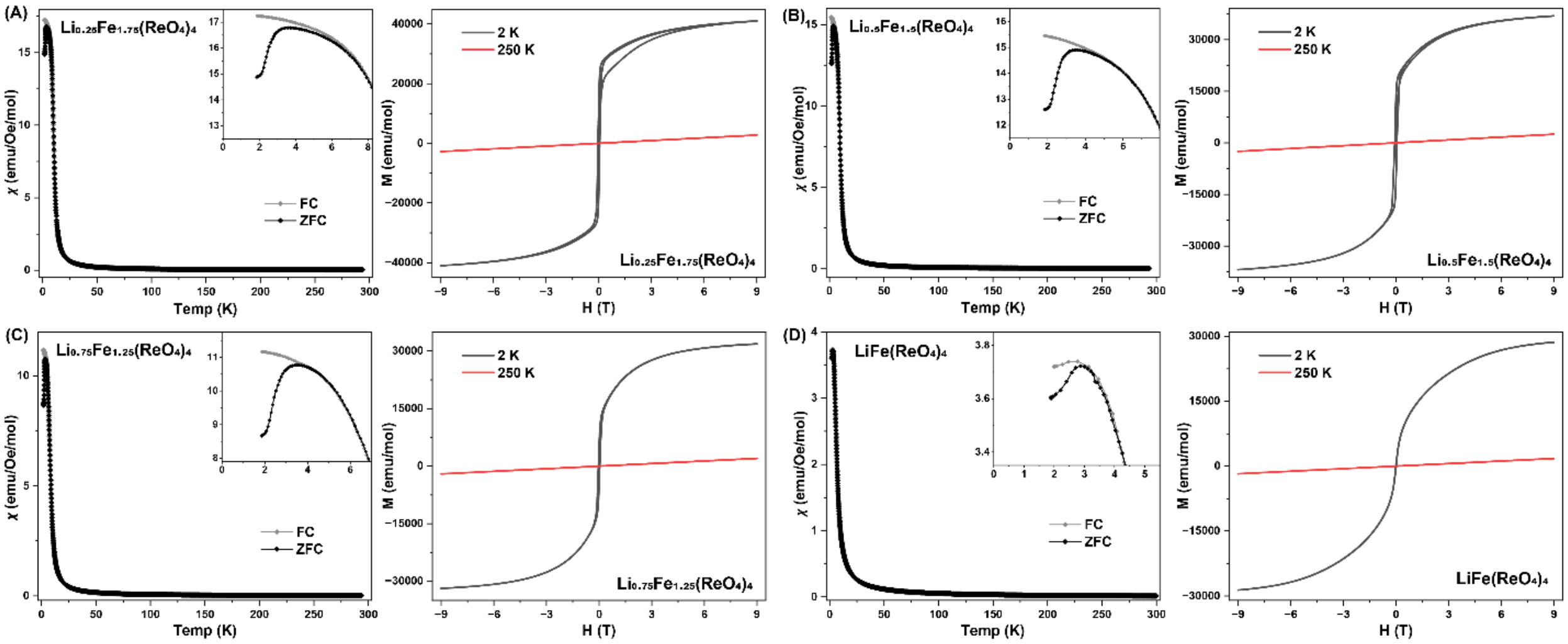

**Figure 4.** The magnetic susceptibility measured from 1.8 to 300 K under 0.1T (ZFC & FC) for $Li_xFe_{2-x}(ReO_4)_4$ polycrystalline powders (left of each panel), together with the field-dependent magnetization data collected at 2 K and 250 K (right of each panel), with (A) x = 0.25, (B) x = 0.5, (C) x = 0.75, (D) x = 1.0.

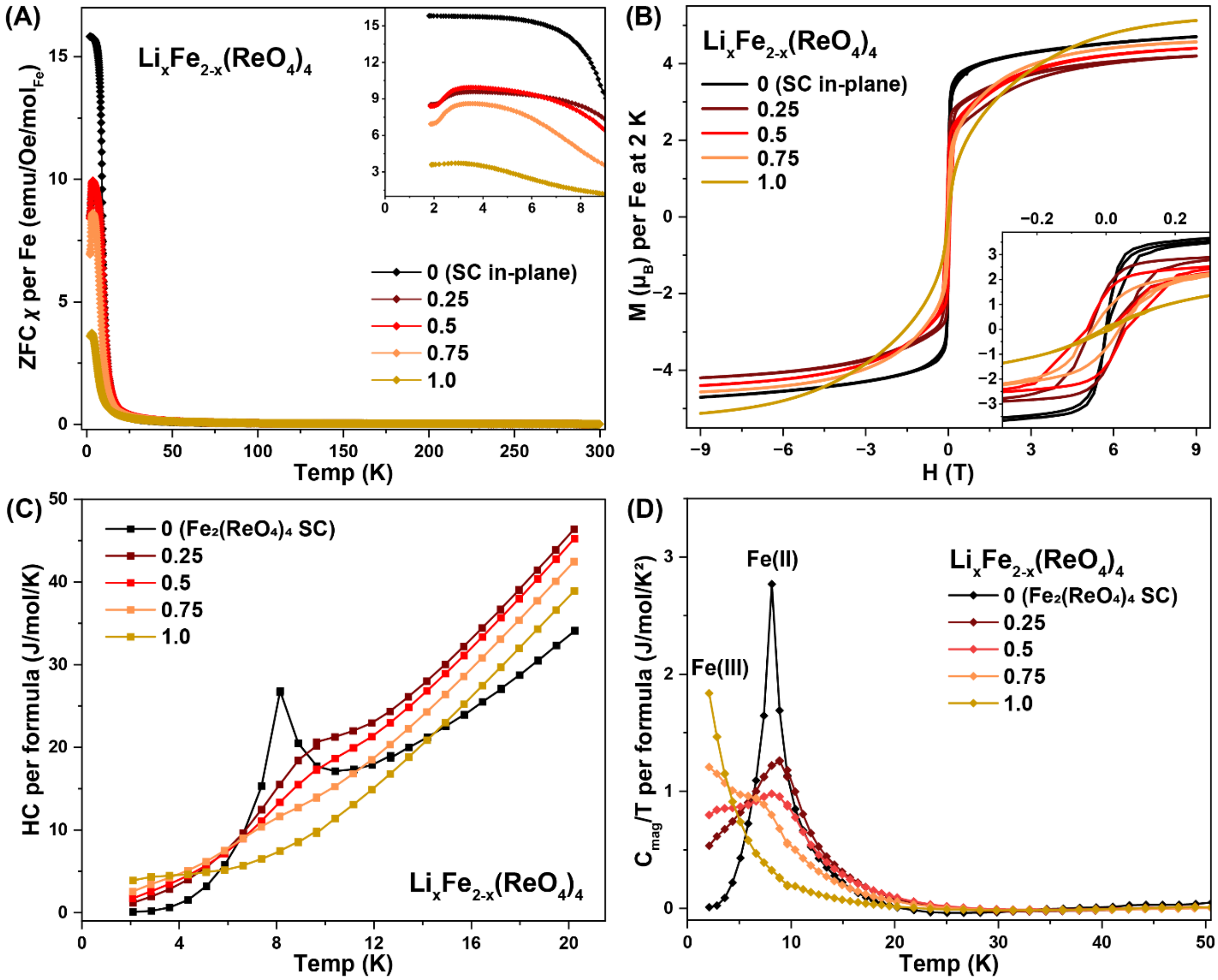

**Figure 5.** The comparison of $Li_xFe_{2-x}(ReO_4)_4$ series with vary x, of (A) ZFC magnetic susceptibility under 0.1 T from 1.8 to 300 K; (B) Field-dependent magnetization per Fe atom at 2 K; (C) Heat capacity under zero-magnetic field from 2-20 K; (D) $C_{mag}/T$ versus temperature. The measurements were carried out on polycrystalline powders / powder-pressed pellets for $Li_xFe_{2-x}(ReO_4)_4$ samples, except for $Fe(ReO_4)_2$, where a single crystal was used for characterizations.

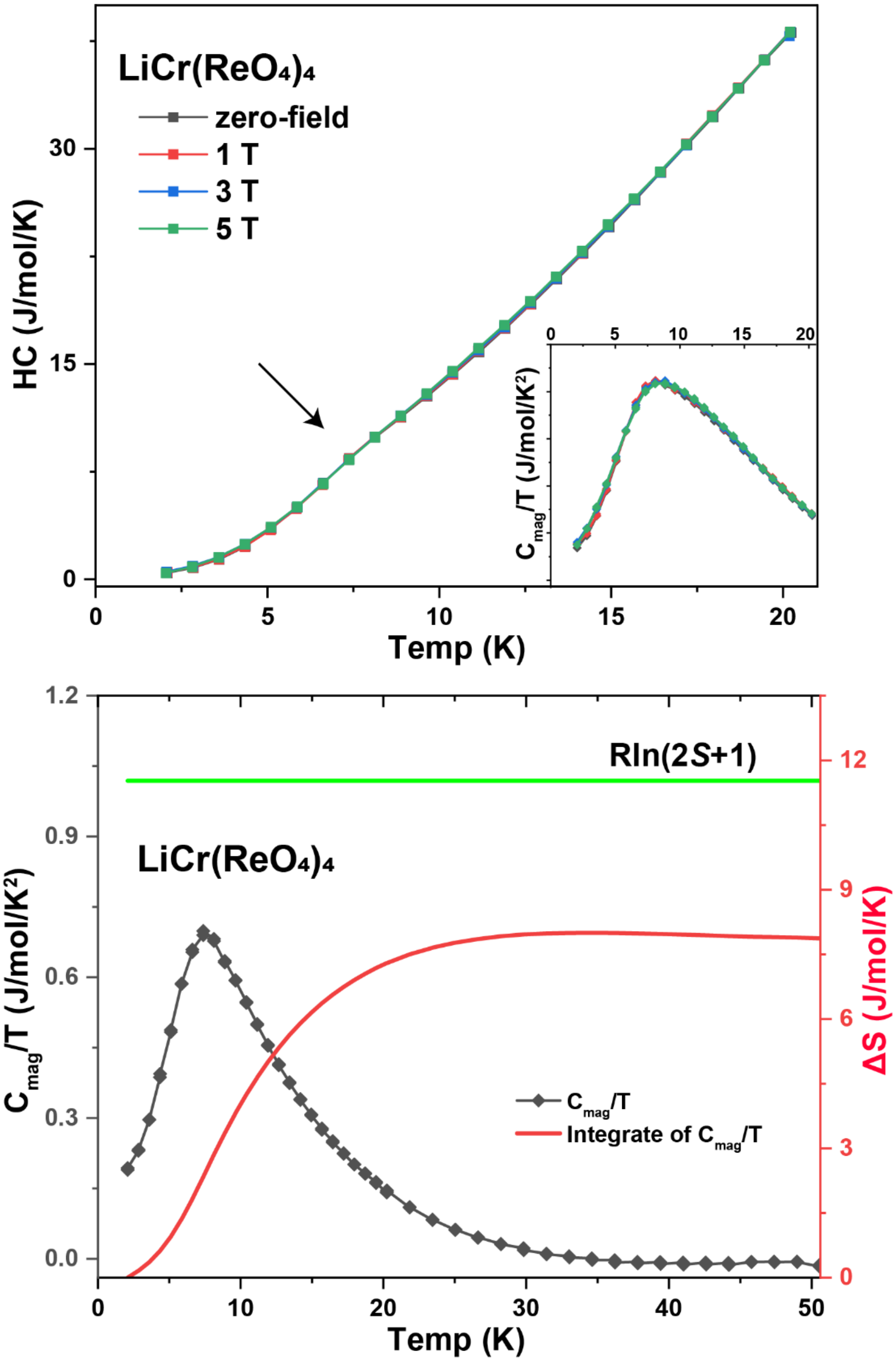

**Figure 6.** The heat capacity (HC) measured on a $LiCr(ReO_4)_4$ powder pressed polycrystalline pellet, under different applied magnetic fields (top), together with $C_{mag}/T$ versus T, with ΔS calculated from the integration of $C_{mag}/T$, plotted on the right *y*-axis (bottom). The green line suggests the theoretical magnetic spin entropy of the system with $S = 3/2$.

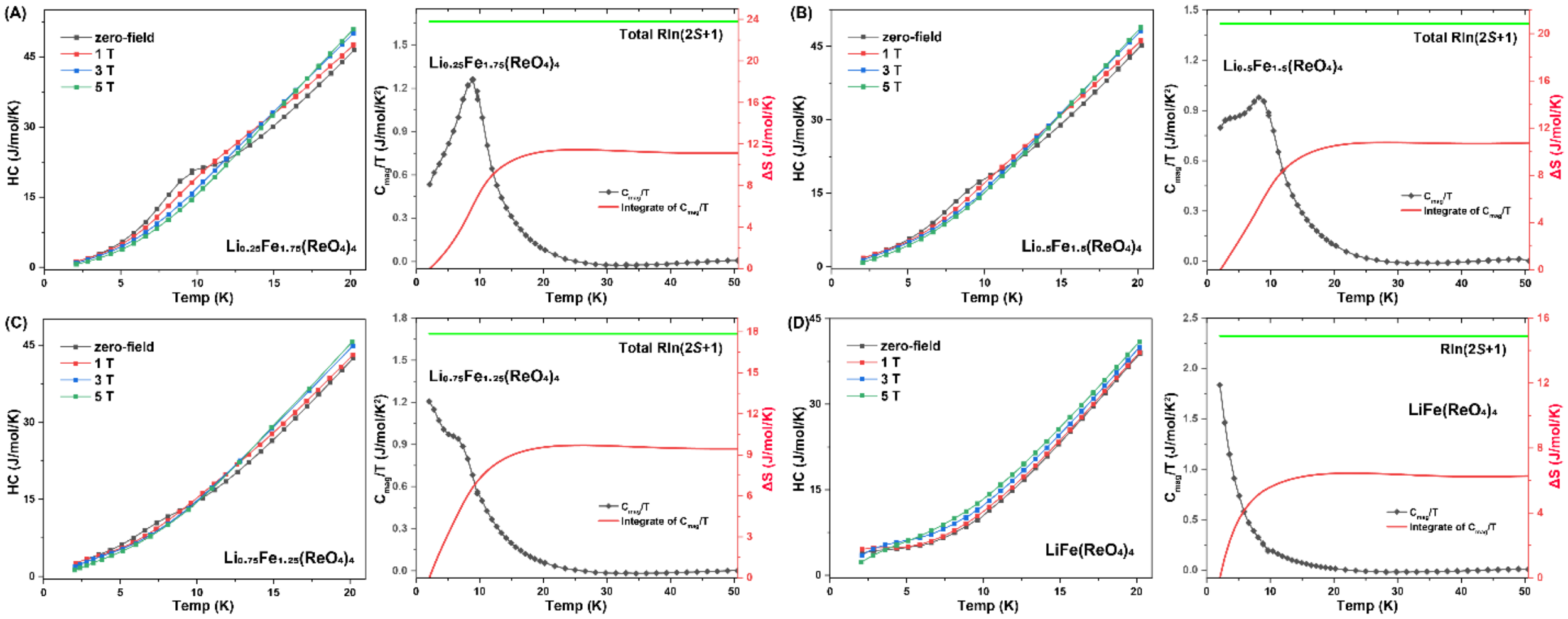

**Figure 7.** The heat capacity (HC) data measured on powder-pressed polycrystalline dense pieces of $Li_xFe_{2-x}(ReO_4)_4$ samples, under different applied magnetic fields (left of each panel), as well as $C_{mag}/T$ versus T, together with ΔS calculated from the integration of $C_{mag}/T$, plotted on the right *y*-axis (right of each panel), and the green lines suggest the total theoretical magnetic spin entropy of each system. (A) x = 0.25, (B) x = 0.5, (C) x = 0.75, (D) x = 1.0.